\documentclass[reprint,aps,pra,superscriptaddress,nofootinbib]{revtex4-2}

\usepackage[T1]{fontenc}
\usepackage{xcolor}
\usepackage{graphicx}
\usepackage{amsmath,amssymb}
\usepackage{bm}
\usepackage{booktabs}
\usepackage[colorlinks=true,citecolor=blue!60!black,linkcolor=blue!60!black,urlcolor=blue!60!black]{hyperref}

\makeatletter
\def\frontmatter@abstractwidth{472\p@}
\def\frontmatter@abstractfont{\small\parindent\z@\relax\adjust@abstractwidth}
\def\frontmatter@preabstractspace{4\p@}
\def\frontmatter@postabstractspace{4\p@}
\makeatother

\begin{document}

\title{Statistical and numerical precision for scaling classical IQP training on GPUs}

\author{Oriol Balló-Gimbernat}
\email{oriol.ballo@eurecat.org}
\affiliation{Eurecat, Centre Tecnològic de Catalunya, Barcelona, Spain}
\affiliation{Centre de Visió per Computador (CVC), Barcelona, Spain}
\affiliation{Universitat Autònoma de Barcelona (UAB), Barcelona, Spain}

\author{Marcelo Sánchez}
\affiliation{NVIDIA, Barcelona, Spain}

\author{Fernando Vilariño}
\affiliation{Centre de Visió per Computador (CVC), Barcelona, Spain}
\affiliation{Universitat Autònoma de Barcelona (UAB), Barcelona, Spain}

\date{\today}

\begin{abstract}
Instantaneous quantum polynomial-time (IQP) circuits can be trained classically with the maximum mean discrepancy (MMD), even when sampling from them is conjectured to be hard. Each training step estimates the loss from two Monte Carlo averages, drawing reference samples for circuit expectations and observables for the kernel, while floating-point precision governs rounding error. In practice, however, counts are chosen heuristically and arithmetic is kept at full precision. Here we derive data-driven sampling counts and relate the required numerical precision to the loss attainable with finite data. Drawing as many reference samples as training points matches the worst-case standard error of the targets, while the effective dimensionality of the data under the kernel sets how many observables are needed. Most published IQP models we study use fewer reference samples and more observables than these scales prescribe. For the arithmetic, we show that training can use the low-precision tensor cores of modern graphics processing units (GPUs). Combining $16$-bit (\texttt{fp16}) forward and $4$-bit (\texttt{NVFP4}) backward inputs raises final MMD$^2$ by a median of at most $2.6\%$ relative to \texttt{fp32} across our benchmarks, while accelerating $1024$-qubit training steps by $3.3\times$ to $4.5\times$ on NVIDIA Blackwell GPUs. Because the observable count applies to any sampled-observable MMD objective and mixed precision transfers to other classically trainable models, such as spectral Born machines, these results make large-scale classical training of quantum generative models practical on existing GPUs.
\end{abstract}

\maketitle

\begin{figure*}[t]
\centering
\includegraphics[width=\textwidth]{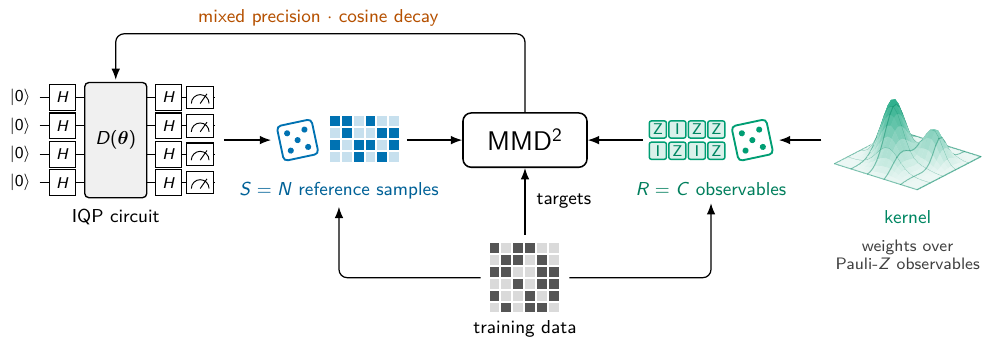}
\caption{Classical IQP training with maximum mean discrepancy (MMD). At each step, the loss compares Pauli-$Z$ expectation values estimated classically from $S$ reference-state samples with target expectations from the $N$ training points, averaged over $R$ observables drawn from the kernel weights. The training data determine both sampling scales: $S=N$ matches the worst-case target standard error and $R=C$ is the kernel sampling rank on the data (Sec.~\ref{sec:settings}). Parameter updates use mixed precision (\texttt{fp16} forward, \texttt{NVFP4} backward) with a cosine step-size decay (Secs.~\ref{sec:step} and~\ref{sec:bits}).}
\label{fig:schematic}
\end{figure*}

\section{Introduction}

Sampling from certain families of instantaneous quantum polynomial-time (IQP) circuits is conjectured to be classically hard~\cite{shepherd2009,bremner2011,bremner2016,bremner2017}. Yet their Pauli-$Z$ expectation values can be estimated efficiently on classical hardware~\cite{vandennest2011}. This makes it possible to train large IQP circuits classically by minimizing a loss built from these expectation values, such as the maximum mean discrepancy (MMD)~\cite{gretton2012,liu2018,rudolph2024,recioarmengol2026}.

Each training step involves two Monte Carlo averages. We estimate circuit expectation values from $S$ reference samples (bit strings drawn from a reference state) and approximate the kernel sum with $R$ observables drawn according to their weights. Published studies use $S$ and $R$ near a thousand or choose $S$ between $64$ and about $6000$~\cite{recioarmengol2026,iqpopt2025,banks2026,huang2026,ballo2025shallow,lee2026,slim2026,ballo2026conditional,shen2026,herrerogonzalez2026,tolotti2026}, and typically leave the number format unspecified. These choices offer little guidance on how to set the precision of training for a new dataset and kernel.

Because generative models are trained on finite datasets, the statistical uncertainty of the data sets a natural scale for both training and evaluation~\cite{bottou2008}. The expected squared MMD between a training sample and its source distribution is the squared-error risk of the empirical kernel mean estimator~\cite{muandet2016}, recently used as a finite-sample MMD baseline for classically trained quantum generative models~\cite{crognaletti2026}; we refer to this scale as the \emph{statistical resolution} of the data. Estimating it from the training data alone lets us normalize test MMD$^2$ without access to the ground truth.

Setting $S=N$, the training set size, matches the worst-case standard error of the targets at any qubit count. For $R$, we ask how many observables must be sampled to accurately approximate the analytical kernel target on the training data, and define the \emph{observable sampling rank} $C$ to quantify this requirement. Combining these counts with a step size that decays to zero averages out sampling noise; Figure~\ref{fig:schematic} summarizes our proposal.

At $16$ qubits we test each sampling scale separately against the exact target it approximates. Even with $R=C/4$, the median change in final population MMD$^2$ relative to using all observables stays within $1\%$ of zero in every setting tested.

Furthermore, we apply our analysis to published IQP models from the literature spanning $16$ to $2048$ qubits~\cite{recioarmengol2026,tolotti2026,kurkin2025,ballo2026conditional}. We find that most models underallocate reference samples and overallocate observables. The observable count depends strongly on how the kernel distinguishes the training data. On the $20$-qubit Hopfield Boltzmann and Bernoulli mixture datasets of Ref.~\cite{tolotti2026}, the guideline uses $46$ and $45$ observables per step, respectively, and achieves comparable MMD$^2$ with less than $4\%$ of the published sample--observable budget. On $16$-qubit parity-check datasets~\cite{kurkin2025}, it assigns $1784$ observables, nearly $40$ times as many despite the smaller qubit count. Across these benchmarks, heuristically chosen $S$ and $R$ often fall far from our derived values. When published settings oversample, our guideline is more efficient, whereas when they undersample, it uses more resources to resolve both statistical estimates more accurately. Notably, higher statistical accuracy does not imply better final performance in every case.

Mixed precision is common in neural-network training~\cite{micikevicius2018,kalamkar2019}. Studies of quantum Monte Carlo~\cite{solinas2026} and photonic quantum machine learning~\cite{slysz2026} use sampling noise to judge how much rounding error is acceptable. We examine this trade-off separately for each operation of the IQP training step.

We compare mixed precision against \texttt{fp32}, which matches \texttt{fp64} within $0.01\%$, on all our benchmarks. Our analysis shows that \texttt{fp16} forward and \texttt{NVFP4} backward inputs retain full-precision fidelity while delivering up to $4.5\times$ faster wall-clock steps on native Blackwell tensor cores at $1024$ qubits, and $5.0\times$ on H100 with \texttt{fp8}~\cite{micikevicius2022fp8} backward inputs. We also test the guideline on spectral Born machines~\cite{huang2026} and discuss its scope for fractional IQP~\cite{bako2026}, fermionic~\cite{bako2025fermionic}, photonic~\cite{gottlieb2026}, and bosonic~\cite{rubioperez2026} Born machines.

The rest of the paper is organized as follows. Section~\ref{sec:setup} introduces classical IQP training. Sections~\ref{sec:settings} and~\ref{sec:bits} derive the sampling and numerical precision guidelines, respectively. Section~\ref{sec:experiments} presents the experimental results, Sec.~\ref{sec:discussion} discusses their implications, and Sec.~\ref{sec:conclusions} concludes.

\section{Classical training of IQP circuits}
\label{sec:setup}

\begin{figure*}[t]
\centering
\includegraphics[width=\textwidth]{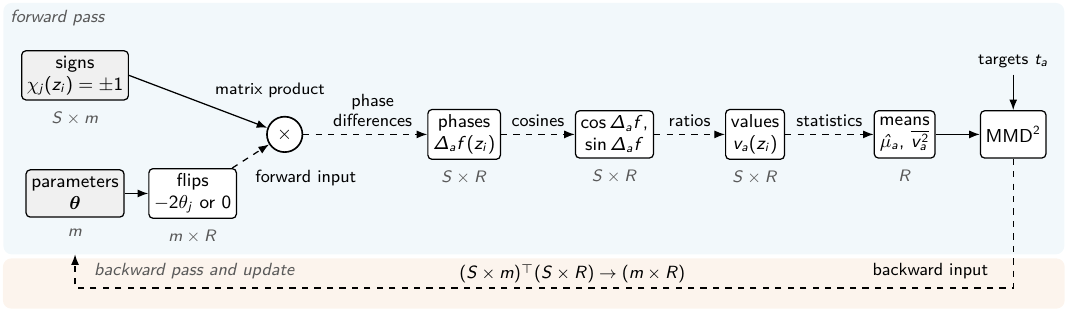}
\caption{One classical IQP training step. In the forward pass, a matrix product computes one phase difference for each pair of reference sample and observable. Phase differences and amplitude ratios give the sample values $v_a$, whose first and second sample moments combine with the training-data targets $t_a$ in the loss estimate (Eq.~\eqref{eq:loss}). Shaded boxes mark the exact $\pm 1$ parity-sign matrix and stored parameters $\bm\theta$, labels below boxes give tensor shapes, and dashed arrows mark the rounding points tested in Sec.~\ref{sec:bits} and Fig.~\ref{fig:formats}.}
\label{fig:overview}
\end{figure*}

\subsection{IQP circuits and the MMD}

An IQP circuit on $n$ qubits consists of a layer of Hadamard gates, a diagonal unitary $D(\bm\theta) = \exp(i\sum_{j=1}^m\theta_jZ^{g_j})$ and a second layer of Hadamard gates. The bit strings $g_j$ specify the supports of the $m$ generators. Measured in the computational basis, the circuit gives the distribution
\begin{equation}
  q_{\bm\theta}(x) = \bigl|\langle x|H^{\otimes n}D(\bm\theta)H^{\otimes n}|0\rangle^{\otimes n}\bigr|^2 .
  \label{eq:iqp}
\end{equation}

For a bit string $a\in\{0,1\}^n$, we write $Z^a=\bigotimes_{i=1}^n Z^{a_i}$ for the corresponding Pauli-$Z$ string. The expectation value of each Pauli-$Z$ observable is the mean of its parity over the circuit's output distribution, $\mu_a(\bm\theta)=\mathbb E_{x\sim q_{\bm\theta}}[(-1)^{a\cdot x}]$. These expectation values can be estimated classically in polynomial time to additive accuracy~\cite{vandennest2011}.

The squared MMD~\cite{gretton2012} compares Pauli-$Z$ expectation values~\cite{rudolph2024}. We consider normalized positive-definite kernels with $K(x,x)=1$ and $K(x,y)=k(x\oplus y)$, where $\oplus$ denotes bitwise addition modulo two. By Bochner's theorem on bit strings~\cite{rudin1962,rudolph2024}, each such kernel defines a probability distribution $P$ over observables such that
\begin{equation}
  K(x,y) = \sum_a P(a)\,(-1)^{a\cdot(x\oplus y)}.
  \label{eq:kernel}
\end{equation}
The training objective is then
\begin{equation}
  \mathrm{MMD}^2(q_{\bm\theta}, p_{\mathrm{data}}) = \sum_a P(a)\bigl(\mu_a(\bm\theta) - t_a\bigr)^2.
  \label{eq:mmd}
\end{equation}
Here $p_{\mathrm{data}}$ is the empirical distribution of the $N$ training points and the target $t_a$ is the mean of $(-1)^{a\cdot x}$ over them. We call $\mu_a - t_a$ the \emph{misfit} of observable $Z^a$. The kernel determines how much each misfit contributes to the loss.

\subsection{One training step}

The sum in Eq.~\eqref{eq:mmd} runs over $2^n$ observables. We estimate both this sum and the circuit's expectation values by Monte Carlo sampling~\cite{recioarmengol2026} (Fig.~\ref{fig:overview}).

Each training step draws $S$ independent bit strings $z$ from the squared amplitudes of the reference state, the input state in the Hadamard basis~\cite{vandennest2011}. We call them \emph{reference samples}. It also draws $R$ observables from $P$ conditioned on $a\neq0$, each with weight $(1-P(0))/R$~\cite{rahimi2007}. We assume $P(0)<1$ since the identity alone gives zero loss. Observables share reference samples within each bandwidth. For Gaussian mixtures, the released-model runs draw independent reference samples across bandwidths, while the format tests share them.

In the Hadamard basis, $Z^a$ becomes $X^a$, which maps $|z\rangle$ to $|z\oplus a\rangle$. The diagonal unitary gives $|z\rangle$ the phase $f_{\bm\theta}(z)=\sum_{j=1}^m\theta_j\chi_j(z)$, where $\chi_j(z)=(-1)^{g_j\cdot z}$ is the parity of generator $g_j$ on $z$. Flipping the bits in $a$ reverses the sign of precisely those parities for which $g_j\cdot a$ is odd. The phase difference is therefore
\begin{equation}
  \begin{aligned}
    \Delta_a f_{\bm\theta}(z) &= f_{\bm\theta}(z\oplus a)-f_{\bm\theta}(z) \\
    &= -2\sum_{j:\,g_j\cdot a\ \mathrm{odd}}\theta_j\,\chi_j(z).
  \end{aligned}
  \label{eq:estimator}
\end{equation}
For the input $|0\rangle^{\otimes n}$, the reference samples are uniform and each gives the observable a value $v_a(z)=\cos\Delta_a f_{\bm\theta}(z)$ with mean $\mu_a$. Other inputs, such as the spin-symmetric state of Ref.~\cite{recioarmengol2026} or conditional encoders~\cite{ballo2026conditional}, multiply $e^{i\Delta_af_{\bm\theta}(z)}$ by the ratio of the reference-state amplitudes at $z\oplus a$ and $z$ before taking the real part.

Computing all $SR$ phase differences reduces to one matrix product between an $S\times m$ matrix of signs and an $m\times R$ matrix with entry $-2\theta_j$ where $g_j\cdot a$ is odd and zero elsewhere.

Let $\hat\mu_a$ and $\overline{v_a^2}$ denote the first and second sample moments of $v_a$ across the $S$ reference samples. Squaring $\hat\mu_a$ overestimates $\mu_a^2$ by $\operatorname{Var}(\hat\mu_a)$ in expectation; averaging products over distinct samples gives an unbiased estimate in $O(S)$ time instead. Up to the factor $1-P(0)$ and a term independent of the parameters, the loss estimate is the mean over the $R$ observables of
\begin{equation}
  \begin{aligned}
    \frac{1}{S(S-1)}\sum_{i\neq i'}v_a(z_i)\,v_a(z_{i'}) - 2\,t_a\,\hat\mu_a \\
    = \frac{S\hat\mu_a^2 - \overline{v_a^2}}{S-1} - 2\,t_a\,\hat\mu_a.
  \end{aligned}
  \label{eq:loss}
\end{equation}
Since the sampling laws are independent of $\bm\theta$, differentiating this estimate gives an unbiased estimate of the training gradient before rounding. In the backward pass, the transpose of the sign matrix multiplies the matrix of phase gradients. The forward and backward products dominate the cost of a step. Each requires $O(SRm)$ operations and has one input consisting entirely of exact $\pm1$ signs.

\section{Reference samples and observables}
\label{sec:settings}

\subsection{Reference samples}
\label{sec:samples}

We choose the number of reference samples to match the precision with which the training data determine the target expectation values.

Each data point gives observable $Z^a$ a parity $(-1)^{a\cdot x}$ of $\pm1$, whose mean over the underlying distribution $p^\star$ is $\mu_a^\star$. The target $t_a$, an average over $N$ independent data points, therefore has variance
\begin{equation}
  \operatorname{Var}(t_a)=\frac{1-(\mu_a^\star)^2}{N}\leq\frac{1}{N}.
\end{equation}
This uncertainty remains even if the circuit's expectation values are computed exactly.

A reference sample $z$ gives the same observable a value $v_a(z)$ with mean $\mu_a$ and second moment at most one. For the input $|0\rangle^{\otimes n}$, this follows because $v_a(z)$ is a cosine. For other inputs, the sampling probability cancels the squared denominator of the amplitude ratio. Averaging over $S$ independent reference samples therefore gives
\begin{equation}
  \operatorname{Var}(\hat\mu_a)\leq\frac{1-\mu_a^2}{S}\leq\frac{1}{S}.
  \label{eq:shot-bound}
\end{equation}

With $S=N$, both standard errors have the same upper bound, $1/\sqrt N$, regardless of the number of qubits, the circuit or the kernel. Whenever the circuit reproduces an observable's true expectation value, $\mu_a=\mu_a^\star$, we also have $\operatorname{Var}(\hat\mu_a)\leq\operatorname{Var}(t_a)$.

If the circuit reproduces the underlying distribution, summing over observables at their kernel weights gives
\begin{equation}
  \begin{aligned}
    \mathbb E_z\sum_a P(a)(\hat\mu_a-\mu_a)^2
    &\leq \sum_a P(a)\frac{1-(\mu_a^\star)^2}{N}\\
    &=\mathbb E_{\mathrm{data}}\mathrm{MMD}^2(p_{\mathrm{data}},p^\star).
  \end{aligned}
  \label{eq:self-distance}
\end{equation}
The right-hand side is the statistical resolution of the data~\cite{muandet2016,crognaletti2026}, which is at most $1/N$. When the circuit matches the target expectations, setting $S=N$ keeps the kernel-weighted mean squared error of the estimated circuit expectations at or below this resolution.

For a minibatch of $B$ independent draws with replacement from a fixed training set, the variance of the minibatch target around $t_a$ is $(1-t_a^2)/B\leq 1/B$. Matching the per-step bounds gives $S=B$ (Sec.~\ref{sec:published} uses $S=B=450$). Redrawing the minibatch averages out fluctuations around $t_a$ across steps. The error of $t_a$ relative to the population mean remains fixed.

These bounds concern expectation values. Gradient precision also depends on their derivatives. Section~\ref{sec:samples-results} tests how the training objective varies with $S$.

\subsection{Observables}
\label{sec:masks}

The effective rank measures how many independent directions contribute to the geometry of the data as seen by the kernel. We show how it determines the number of observables needed to resolve this geometry, modulated by how uniformly different observables vary across the dataset.

Let $\chi_a$ denote the vector of parities of observable $Z^a$ across the $N$ training points and $\tilde\chi_a$ its zero-mean counterpart obtained by subtracting its dataset mean $t_a$. Averaging the outer products $\tilde\chi_a\tilde\chi_a^\top$ over independent draws from $P$ conditioned on $a\neq0$ gives the \emph{centered Gram matrix}, whose entries hold the pairwise kernel similarities centered with respect to the training data:
\begin{equation}
  \tilde K=\mathbb E_a[\tilde\chi_a\tilde\chi_a^\top].
\end{equation}

Thus $\tilde K$ is the centered Gram matrix of the original kernel divided by $1-P(0)$. For $\tilde K\neq 0$, we define the \emph{sampling rank} of the kernel on the data as
\begin{equation}
  C=\frac{\mathbb E_a[\operatorname{Var}(\chi_a)^2]}
          {\mathbb E_{a,b}[\operatorname{Cov}(\chi_a,\chi_b)^2]}-1,
  \label{eq:c}
\end{equation}
where variances and covariances are taken over the training data. The numerator measures how strongly individual observables vary across the data. The denominator measures how much of that variation they share. When many observables carry the same information, fewer draws suffice; conversely, when observables carry distinct information, either because the data spread structure across many features or because the kernel misses the geometry of the data, more draws are needed.

The sampled observables act as random features~\cite{rahimi2007,rudi2017,dai2014}. Let $\tilde K_R = R^{-1}\sum_{r=1}^R \tilde\chi_{a_r}\tilde\chi_{a_r}^\top$ be the empirical centered Gram matrix estimated from $R$ sampled observables. For independent draws $a,b$ conditioned on $a\neq 0$, the trace and squared Frobenius norm of $\tilde K$ satisfy
\begin{equation}
  \begin{aligned}
    \operatorname{tr}\tilde K &= N\,\mathbb E_a[\operatorname{Var}(\chi_a)],\\
    \|\tilde K\|_F^2 &= N^2\,\mathbb E_{a,b}[\operatorname{Cov}(\chi_a,\chi_b)^2].
  \end{aligned}
  \label{eq:gram-identities}
\end{equation}
Because the $R$ draws are independent, averaging reduces the single-draw squared Frobenius error $\mathbb E_a\|\tilde\chi_a\|^4 - \|\tilde K\|_F^2$ by a factor of $R$~\cite{rahimi2007,sutherland2015}. Using $\|\tilde\chi_a\|^2 = N\operatorname{Var}(\chi_a)$ and normalizing by $\|\tilde K\|_F^2$ yields the exact relative error identity
\begin{equation}
  \frac{\mathbb E\|\tilde K_R-\tilde K\|_F^2}{\|\tilde K\|_F^2}=\frac{C}{R}.
  \label{eq:gram-error}
\end{equation}
Equation~\eqref{eq:gram-error} gives $C$ a direct operational meaning: the relative root-mean-square error of the sampled Gram matrix is $\sqrt{C/R}$. For $C>0$, the scale $R=C$ corresponds to unit relative error, which decreases as $1/\sqrt{R}$ with further draws. When $C=0$, a single draw reproduces the centered Gram matrix exactly.

Notably, two parities can agree on every training example and still have different derivatives of their model expectations. Thus $C$ alone cannot determine gradient precision or the number of steps to convergence; Section~\ref{sec:masks-results} evaluates how training responds as $R$ drops below $C$.

To connect $C$ to the dimensionality of the dataset under the kernel, we quantify the effective rank of $\tilde K$ via its participation ratio~\cite{mazzucato2016,domingo2026reservoirs}, $r_{\mathrm{eff}}(\tilde K)=(\operatorname{tr}\tilde K)^2/\|\tilde K\|_F^2$, which counts how many orthogonal directions carry most of the kernel's variance (at most $N-1$). Substituting Eq.~\eqref{eq:gram-identities} yields
\begin{equation}
  C+1=r_{\mathrm{eff}}(\tilde K)
  \frac{\mathbb E_a[\operatorname{Var}(\chi_a)^2]}
       {(\mathbb E_a[\operatorname{Var}(\chi_a)])^2}.
  \label{eq:effective-rank}
\end{equation}
The second factor measures how uniformly observable variances are distributed across the kernel: it equals one when every drawn observable varies equally over the data and exceeds one when some observables vary much more than others (for instance, when the kernel frequently draws observables that are nearly constant on the training set, which can push $C$ above $N$). In our benchmarks this factor stays below $1.013$, so $C$ tracks $r_{\mathrm{eff}}(\tilde K)$ closely.

\begin{figure*}[t]
\centering
\includegraphics[width=\textwidth]{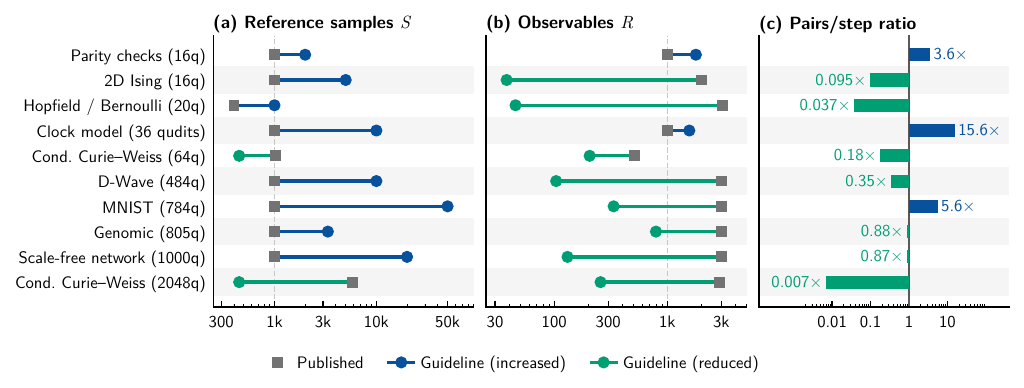}
\caption{Published and guideline sampling counts across papers from the literature, ordered by system size. Panels (a) and (b) compare the number of reference samples $S$ and observables $R$ per step, using minibatch size $S=B=450$ for conditional Curie--Weiss (Sec.~\ref{sec:samples}). Dashed lines mark $1000$ in both panels. Panel (c) divides the guideline's $SR$ by the published $SR$. The Hopfield and Bernoulli datasets share a row because both have $N=1000$ and similar $R$ ($46$ and $45$, averaged). Benchmarks include synthetic parity-check datasets~\cite{kurkin2025}, released IQP models~\cite{recioarmengol2026}, Hopfield Boltzmann and Bernoulli mixture datasets~\cite{tolotti2026}, the $36$-qudit clock model~\cite{huang2026}, and conditional Curie--Weiss~\cite{ballo2026conditional}.}
\label{fig:sampling-rank}
\end{figure*}

We set $R=\max(2,\lceil C\rceil)$ once before training. Up to $20$ qubits we can compute $C$ exactly by enumerating the observables. For larger systems, Eq.~\eqref{eq:gram-identities} gives the denominator of Eq.~\eqref{eq:c} directly as $\|\tilde K\|_F^2/N^2$ from the kernel matrix on the training data, so we estimate only the numerator by averaging $(1-t_a^2)^2$ over drawn observables until the ratio of the standard error to the sample mean falls below $1\%$. In practice, $512$ to $1024$ observables per bandwidth sufficed; Figure~\ref{fig:sampling-rank} compares the resulting guideline counts $(S,R)$ against the published setups across all literature benchmarks.

For stratified sampling from a kernel mixture, we compute one sampling rank and split $R$ across bandwidths in proportion to their weights after excluding the identity ($a=0$) and renormalizing. We round each count up and recombine the within-bandwidth means using those same renormalized bandwidth weights. The format tests normalize the loss over nonidentity observables, omitting the overall factor $1-P(0)$. Stratification removes the variance from choosing the bandwidth~\cite{cochran1977}.

\subsection{Step-size decay}
\label{sec:step}

Choosing $S$ and $R$ fixes the sampling variance of a single training step, but does not by itself guarantee convergence to a minimum. In fact, near a minimum, the true gradient vanishes while the Monte Carlo noise from both reference samples and drawn observables persists. Under a constant step size, this residual noise keeps the parameters oscillating in a neighborhood of the minimum.

A standard response in stochastic optimization~\cite{byrd2012,balles2017,bollapragada2018} and variational quantum energy minimization~\cite{sweke2020,arrasmith2020,kubler2020,gu2021} is to increase batch sizes or shot counts progressively as gradients shrink. However, in our case, raising $S$ and $R$ late in training makes each update progressively more expensive while driving estimator noise well below the fixed target uncertainty of the training set.

By default, we keep $S$ and $R$ fixed at their data-driven scales and decay the step size to zero with a cosine schedule~\cite{loshchilov2017}. Lowering the step size leaves the per-step gradient variance unchanged, yet suppresses the resulting parameter fluctuations at zero extra cost per step. Furthermore, because fresh reference samples and observables are redrawn at every iteration, decaying updates average out Monte Carlo noise across steps, enabling even reduced counts such as $R=C/4$ to match the analytical kernel closely (Sec.~\ref{sec:masks-results}). In contrast, holding a constant step size raises final MMD$^2$ by up to $80\%$ in our tests, and reusing a single fixed set of observables degrades the loss by more than an order of magnitude (Appendix~\ref{app:methods}).

\section{Number formats}
\label{sec:bits}

The computational cost of each training step is dominated by two matrix products: a forward product using the circuit parameters and a backward product using the phase gradients (Fig.~\ref{fig:overview}). Both multiply their inputs by exact $\pm 1$ parity signs, yet rounding errors enter the two products asymmetrically. Rounding the forward input perturbs the circuit parameters at which the gradient is evaluated, creating a systematic shift that additional reference samples or observables cannot average out; rounding the statistics or targets can likewise displace the minimum. By contrast, the backward input scales with the estimated misfits and shrinks as training approaches a minimum.

To judge how much rounding error is acceptable, we compare it against the best fit attainable from $N$ training points. Whereas statistical resolution depends only on the data distribution, the kernel and $N$, the accuracy of a trained model also reflects its expressivity. Let $\bm\theta_N$ denote a local minimizer of the training objective without sampling or rounding errors; we define the \emph{reference loss}
\begin{equation}
  F_N = \mathrm{MMD}^2(q_{\bm\theta_N}, p^\star).
  \label{eq:floor-data}
\end{equation}
Near a nondegenerate local minimum, a parameter displacement proportional to $u$ typically raises the training objective by order $u^2$, where $u$ is the unit roundoff~\cite{higham2002}. The coefficient depends on the curvature and the direction and scale of the displacement. If this coefficient stays comparable and $F_N$ falls as $1/N$, the excess relative to $F_N$ grows linearly in $N$ at fixed $u$. Keeping it constant then requires $u\propto 1/\sqrt{N}$, or one extra mantissa bit per fourfold increase in $N$. Persistent model or optimization error can change this scaling. We test the recipe on an IQP teacher up to $N=10^6$, where it adds $0.33\%$ of $F_N$ to the training objective and passes the separate $5\%$ population test (Sec.~\ref{sec:formats-results}).

These considerations translate directly into a concrete mixed-precision recipe. For the forward pass, we recommend \texttt{fp16} inputs, phase differences and cosines. At the same $16$-bit storage width as \texttt{bf16}, \texttt{fp16} provides $10$ precision bits rather than $7$, offering three extra bits of accuracy while retaining sufficient dynamic range for circuit parameters and phases. We retain \texttt{bf16} only for reference-state amplitude ratios, whose dynamic range can be wider.

\begin{figure}[t]
\centering
\includegraphics[width=\columnwidth]{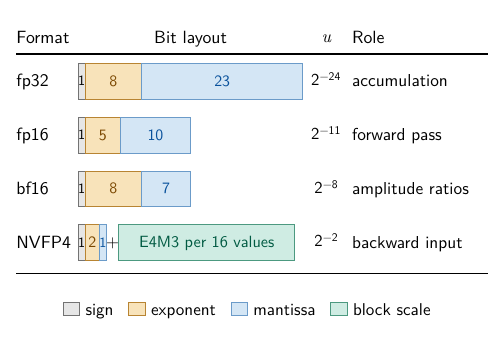}
\caption{Floating-point formats in our mixed-precision recipe. Each bar partitions bits into sign, exponent (scale), and mantissa (spacing), with unit roundoff $u=2^{-(m+1)}$ for $m$ mantissa bits. At $16$ bits, \texttt{bf16} trades mantissa precision for exponent range (used only for reference-state amplitude ratios), while \texttt{fp16} provides finer precision for the forward pass. Accumulation and statistics use \texttt{fp32}, parameters are stored in \texttt{fp64}, and each block of $16$ \texttt{NVFP4} backward inputs shares an $8$-bit \texttt{E4M3} scale factor.}
\label{fig:number-formats}
\end{figure}

For the backward pass, we quantize phase gradients to $4$-bit \texttt{NVFP4}~\cite{nvfp4}. In \texttt{NVFP4}, each block of $16$ values shares a scaling factor set by its largest magnitude, so absolute rounding errors shrink automatically as the misfits decrease near convergence (even though small entries can round to zero). Because rounding to nearest need not preserve the unbiasedness of the gradient estimator~\cite{croci2022}, we verify its impact empirically. Together with \texttt{fp32} accumulation and statistics and \texttt{fp64} parameter storage, this combination forms our recommended mixed-precision configuration (Fig.~\ref{fig:number-formats}), which Sec.~\ref{sec:formats-results} tests.

\begin{figure*}[t]
\centering
\includegraphics[width=\textwidth]{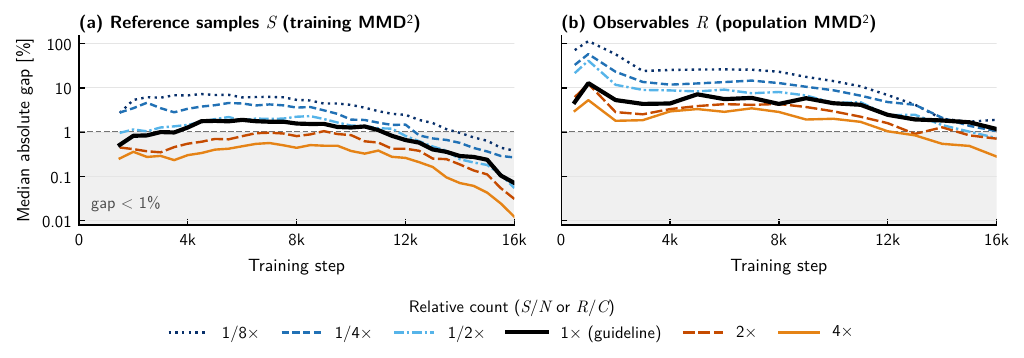}
\caption{Effect of sampling counts on $16$-qubit training ($N=5000$, \texttt{fp32}, cosine decay from $10^{-2}$). (a) Varying reference samples $S$ while summing over all observables, compared against exact training (training MMD$^2$). (b) Varying sampled observables $R$ at $S=N$, compared against the analytical kernel at the same $S$ (population MMD$^2$). Curves show the median absolute percentage gap across paired runs in ten settings, smoothed with a moving average over three consecutive checkpoints. Shading marks gaps below $1\%$.}
\label{fig:counts}
\end{figure*}

\section{Results}
\label{sec:experiments}

\subsection{Setup}
\label{sec:setup-experiments}

We evaluate the sampling and numerical precision guidelines across three settings: $16$- to $1024$-qubit benchmarks (Ising lattices, random-bond Ising chains, Curie--Weiss models, IQP teachers, MNIST and bars and stripes), published IQP models up to $2048$ qubits~\cite{recioarmengol2026,kurkin2025,tolotti2026,ballo2026conditional}, and a $36$-qudit spectral Born machine~\cite{huang2026}. We isolate the two sources of sampling error using two reference calculations: the \emph{analytical kernel}, which sums over all observables but estimates circuit expectation values from $S$ reference samples, and the \emph{exact training}, which also computes the circuit expectation values exactly. Both references are available only up to $20$ qubits.

To compare models consistently across datasets and kernels, we evaluate final squared MMD to the true distribution exactly up to $20$ qubits and on held-out data or known target expectations for larger systems. Before training, we estimate the statistical resolution in Eq.~\eqref{eq:self-distance} as $(1-\bar K)/N$, where $\bar K$ is the mean of $K(x_i, x_j)$ over pairs of distinct training points~\cite{gretton2012}. Dividing the unbiased test MMD$^2$ by this estimated statistical resolution anchors evaluation to the finite-sample scale. For independent training and test draws from the same distribution, a perfect model scores zero in expectation, whereas memorizing the training sample scores one (noting that the ratio of two estimates can carry small finite-sample bias).

Unless stated otherwise, our benchmarks use $N=5000$ training points, circuits containing all single-qubit generators plus a two-qubit generator on each graph edge (heavy-hex, square grid, or complete $2$-local), and Adam~\cite{kingma2015} for $16\,000$ steps. When comparing sampling allocations, we match the total number of $SR$-pairs (reference samples times observables) across training. Full dataset, kernel and run details appear in Appendix~\ref{app:methods}.

\subsection{Reference samples}
\label{sec:samples-results}

The median absolute gap to exact training decreases as $S$ increases (Fig.~\ref{fig:counts}a). At $S=N$, it falls from $1.3\%$ after $4000$ steps to $0.07\%$ after $16\,000$. Doubling $S$ to $2N$ reduces the final training-objective gap to $0.03\%$ (and to $0.01\%$ at $4N$), reflecting the $1/S$ decay of residual Monte Carlo optimization variance around the empirical minimum. At $S=N$, however, this residual gap is already only $0.2\%$ of the data's statistical resolution and brings no practical gain on the true distribution: relative to $S=N$, raising $S$ to $2N$ or $4N$ at fixed steps changes final population MMD$^2$ by a median of $-0.005\%$. Under a fixed total $SR$-pair budget, raising $S$ to $4N$ quarters the step count and worsens final population MMD$^2$ by $2.0\%$ to $3600\%$ across all five settings (Fig.~\ref{fig:equal-compute}).

\subsection{Observable counts and the step size}
\label{sec:masks-results}

The observable count matters most early in training (Fig.~\ref{fig:counts}b). After $4000$ steps, reducing $R$ from $C$ to $C/8$ widens the median absolute gap in population MMD$^2$ to the analytical kernel from $4.4\%$ to $25.4\%$. After $16\,000$ steps the corresponding gaps narrow to $1.2\%$ and $1.9\%$. The smaller early gap motivates $R=C$ as a starting point.

Across settings, the final median gap ranges from $-5.1\%$ to $+1.3\%$ at $R=C$ and lies within $1\%$ of zero at $R=C/4$. Appendix~\ref{app:methods} summarizes the paired results and isolates the effects of decay and observable reuse.

At a fixed sample--observable budget, smaller counts allow more optimization steps. Reducing $R$ to $C/2$ or $C/4$ matches or improves the median final MMD$^2$ in every setting tested (Fig.~\ref{fig:equal-compute}). Reducing $S$ to $N/4$ matches or lowers the median by up to $5.8\%$ across all five settings. These runs decay from $10^{-3}$, one tenth of the initial step size in Fig.~\ref{fig:counts}b.

From $32$ to $256$ qubits under a Gaussian kernel (mean weight $4$, $N=5000$), $C$ reflects the underlying correlation structure of each dataset: it stays near $100$ on mean-field Curie--Weiss data (dominated by a collective magnetization mode) and just above $30$ on one-dimensional random-bond Ising chains, whereas on two-dimensional Ising lattices $C$ varies nonmonotonically, from $53$ at $36$ qubits to $314$ at $64$, $176$ at $100$ and $1727$ at $256$.

\subsection{Number formats}
\label{sec:formats-results}

\begin{figure*}[t]
\centering
\includegraphics[width=\textwidth]{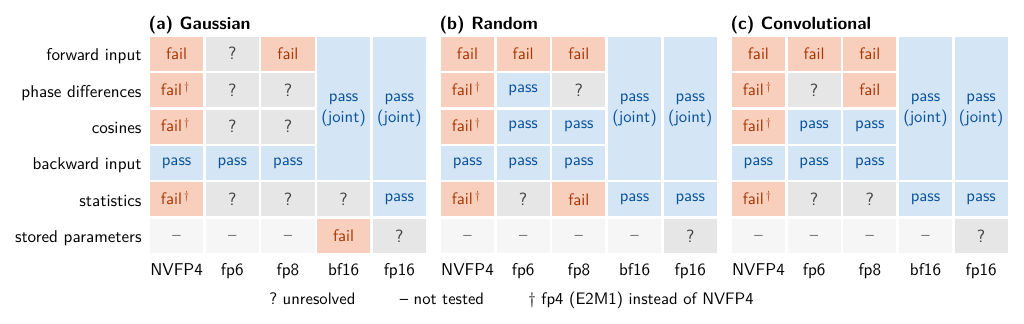}
\caption{Effect of rounding training operations on final MMD$^2$ relative to \texttt{fp32}. Each cell gives the worst verdict across $16$-qubit Ising and IQP teacher benchmarks at $S=N$ and $R=C$ under (a) Gaussian (mean weight $4$, $N=5000$ and $50\,000$), (b) random (mean weight $3$, $N=5000$), and (c) convolutional ($N=5000$) kernels. Merged cells round the first four operations jointly; single cells round one operation at a time. A test passes (fails) if the $95\%$ upper (lower) confidence bound on the MMD$^2$ increase lies below (above) $5\%$, and is otherwise unresolved.}
\label{fig:formats}
\end{figure*}

We use \texttt{fp32} as the reference because its final loss agrees with \texttt{fp64} to within $0.01\%$ in our checks. We allow a $5\%$ increase in final MMD$^2$ and assess each format with $95\%$ confidence bounds (Appendix~\ref{app:methods}).

To choose the formats for the full training step, we first vary precision by operation (Fig.~\ref{fig:formats}). Under all three kernels, rounding the forward input, phase differences, cosines and backward input together to $16$ bits passes the test. With $8$-bit forward inputs alone, the teacher fails and Ising remains unresolved. The backward input passes in every format tested, including \texttt{NVFP4}. Statistics pass in \texttt{fp16}. Rounding the stored parameters to \texttt{bf16} fails under the Gaussian kernel.

Both \texttt{bf16} and \texttt{fp16} pass at $N=5000$ and $50\,000$, so we next test how the passing formats scale with dataset size on a $16$-qubit IQP teacher (synthetic data sampled from a known sparse IQP circuit) from $N=5000$ to $10^6$, measuring excess training objective in units of the reference loss $F_N$ (obtained by refining the \texttt{fp32} endpoint with Newton's method). As $N$ grows, $F_N$ falls as $1/N$ while forward rounding stays fixed: at $N=10^6$, rounding the forward input to \texttt{bf16} adds $34\%$ of $F_N$ (raising median population MMD$^2$ by $57.0\%$), whereas rounding the backward input to \texttt{NVFP4} tracks the shrinking misfits and adds only $0.01\%$ of $F_N$. Combining \texttt{fp16} forward and \texttt{NVFP4} backward inputs passes the $5\%$ test at $N=10^6$ (adding $0.33\%$ of $F_N$; median population MMD$^2$ increase $1.64\%$), whereas \texttt{bf16} forward with \texttt{NVFP4} backward raises median population MMD$^2$ by $40.6\%$.

Across $49$ validation settings spanning $16$ to $1024$ qubits at $N=5000$ or $50\,000$, even $7$-bit \texttt{bf16} forward with \texttt{NVFP4} backward keeps median changes within $\pm 0.81\%$, passes $43$ tests and fails none (the remaining six are unresolved with substantial variation across seeds). Across $37$ tested settings covering all five dataset families and non-isotropic kernels up to $1024$ qubits, the recommended \texttt{fp16} recipe passes $33$ tests, leaves four unresolved and fails none (Appendix~\ref{app:methods}). Because \texttt{bf16} and \texttt{fp16} perform comparably at these dataset sizes ($N\le 50\,000$), the literature benchmarks below that use \texttt{bf16} forward with \texttt{NVFP4} backward inputs lie in the same mixed-precision regime.

\begin{figure*}[t]
\centering
\includegraphics[width=\textwidth]{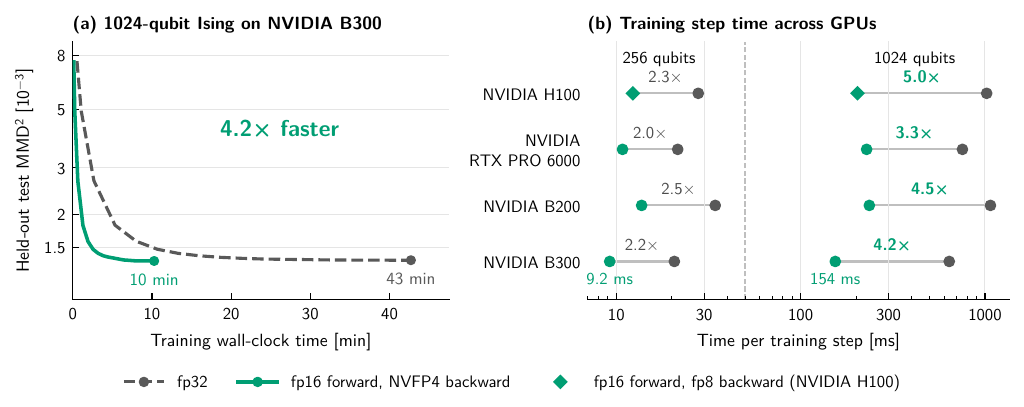}
\caption{Native mixed-precision training on NVIDIA H100 and Blackwell GPUs with cosine decay and guideline counts ($S=N=5000$, $R=\lceil C\rceil$). (a) Held-out test MMD$^2$ versus wall-clock time for a paired $1024$-qubit Ising run on one B300 (\texttt{fp32} versus \texttt{fp16} forward with \texttt{NVFP4} backward inputs). (b) Median step time at $256$ and $1024$ qubits, with speedup labels over \texttt{fp32}. H100 lacks native \texttt{NVFP4} and uses native \texttt{fp8} backward inputs.}
\label{fig:time-to-loss}
\end{figure*}

We measure wall-clock speedups with native low-precision matrix multiplication on $256$-qubit ($m=32\,896$, $R=1723$, $16\,000$ steps) and $1024$-qubit ($m=524\,800$, $R=3738$, $4000$ steps) Ising lattices across four NVIDIA GPUs (H100, RTX PRO 6000 Blackwell, B200 and B300, Fig.~\ref{fig:time-to-loss}). On every GPU and at both sizes, the mixed-precision recipe matches the \texttt{fp32} final held-out test MMD$^2$ within $0.7\%$ (median over seeds), with \texttt{fp8} backward inputs on H100, which lacks \texttt{NVFP4}. Its steps run $2.0\times$ to $2.5\times$ faster at $256$ qubits and $3.3\times$ to $5.0\times$ faster at $1024$ qubits, where the $(R,m)$ matrix reaches $1.96\times 10^9$ entries. On a single B300, the $1024$-qubit run finishes in about $10$ minutes instead of $43$ (Fig.~\ref{fig:time-to-loss}a). Step profiling on H100 shows that \texttt{fp16}+\texttt{fp8} cuts matrix-multiplication time by $6.8\times$ ($891\,$ms to $131\,$ms), while time outside the matrix products remains near $72\,$ms per step.

\subsection{IQP models from the literature}
\label{sec:published}

The released models~\cite{recioarmengol2026} fix $S=1000$ reference samples and $R=1000$ observables per bandwidth regardless of dataset size. Because the training sets span $N=3338$ to $50\,000$ examples, fixing $S=1000$ makes the upper bound on the reference-sample variance ($1/S$) $3.3$ to $50$ times larger than the corresponding bound on the target variance ($1/N$), while drawing $1000$ observables per bandwidth oversamples the sampling rank $C$ by factors of $3.8$ to $55$. Setting $S=N$ and rounding up each bandwidth allocation separately therefore rebalances both counts: on $16$-qubit $2$D Ising ($N=5000$), $S$ increases fivefold to match the dataset's resolution while $R$ drops from $2000$ to $38$, reducing pairs per step to $9.5\%$ of the published count. On MNIST ($N=50\,000$), matching the $50$-fold finer statistical resolution of the training set requires raising $S$ fiftyfold while cutting $R$ from $3000$ to $335$, resulting in $5.58$ times as many pairs per step.

In units of statistical resolution, test MMD$^2$ is $0.88$ on the released $2$D Ising model and $2.8$ to $160$ on the larger models. For a common baseline, we retrain at the published counts with our mixed-precision recipe and cosine decay; test MMD$^2$ falls by $6$ to $51\%$ relative to the released parameters (Table~\ref{tab:released}), a gain from retraining and the recipe rather than from the counts alone.

Because matching $S=N$ substantially increases per-step cost whenever $N\gg 1000$, comparisons on large datasets depend on what is held fixed (Table~\ref{tab:released}). On MNIST, the guideline lowers test MMD$^2$ by $5.2\%$ at equal steps ($3000$), whereas matching total $SR$-pairs leaves only $538$ steps and raises test MMD$^2$ by $38.8\%$. On $2$D Ising, by contrast, cutting excess observables matches retraining at equal steps and lowers test MMD$^2$ by $3.7\%$ at equal total pairs. On D-Wave and genomic data, changes at matched total pairs stay below $1\%$ in magnitude, while the scale-free network degrades under both comparisons (Table~\ref{tab:released}).

\begin{figure*}[t]
\centering
\includegraphics[width=\textwidth]{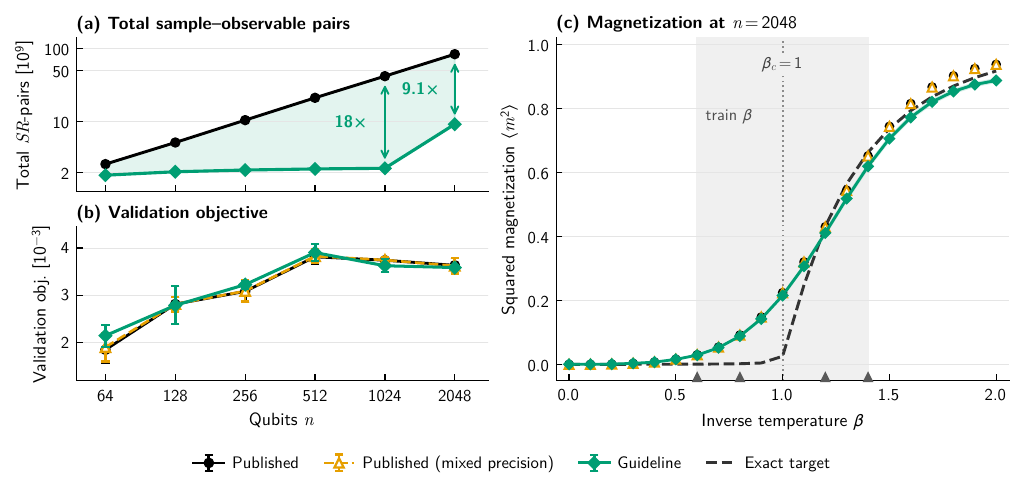}
\caption{Conditional Curie--Weiss benchmark~\cite{ballo2026conditional} across $64$ to $2048$ qubits. (a) Total sample--observable pairs over training for published counts ($5000$ steps) and the guideline ($20\,000$ steps for $\le 1024$ qubits, $80\,000$ at $2048$ qubits). (b) Validation objective for published \texttt{fp32}, published with mixed precision, and the guideline. (c) Squared magnetization at $2048$ qubits across $\beta_c=1$. Shading and triangles indicate the training range $\beta\in\{0.6,0.8,1.2,1.4\}$.}
\label{fig:conditional-scaling}
\end{figure*}

We tested conditional IQP circuits with complex amplitude ratios on the Curie--Weiss benchmark~\cite{ballo2026conditional} from $64$ to $2048$ qubits (Fig.~\ref{fig:conditional-scaling}). For the format benchmark we use $5000$ steps and the published counts, which grow approximately as $\sqrt n$ from $S=1024$, $R=512$ to $S=5824$, $R=2880$. Relative to \texttt{fp32}, the largest median paired increase in the validation objective with \texttt{fp16} forward and \texttt{NVFP4} backward inputs was $2.6\%$ at $64$ qubits; at the other five sizes, median changes remained within $\pm0.5\%$ (Fig.~\ref{fig:conditional-scaling}b).

For the sampling comparison, we set $S=B=450$ and $R=\max(2,\lceil C_B\rceil)$ separately for each condition and bandwidth, reducing pairs per step by factors of $5.7$ to $145$. At $1024$ and $2048$ qubits, $5000$ steps left the mean objective above $0.16$ in all three formats (versus $3.6\times 10^{-3}$ at convergence), because the much smaller per-step budget requires more optimization updates. With longer schedules (Fig.~\ref{fig:conditional-scaling}), the guideline matches or improves the published \texttt{fp32} validation objective at $1024$ and $2048$ qubits ($-3.1\%$ and $-1.1\%$, versus $+18.3\%$ at $64$ qubits) while using $18.2$ and $9.1$ times fewer total pairs, respectively (Fig.~\ref{fig:conditional-scaling}a,b), and the $2048$-qubit model reproduces the ferromagnetic transition across $\beta_c=1$ (Fig.~\ref{fig:conditional-scaling}c). Because the validation objective emphasizes the worst temperature, averaging MMD$^2$ equally over temperatures and seeds instead gave increases of $14.6\%$ and $39.1\%$, respectively.

\subsection{Spectral Born machines}
\label{sec:spectral}

To test whether the guideline extends beyond qubit-based circuits, we adopt the $36$-qudit $16$-state clock-model benchmark ($N=10^4$) from Ref.~\cite{huang2026}. Spectral Born machines replace binary parities with complex characters, so the forward factors are no longer exact in \texttt{bf16}. Because the MMD$^2$ loss depends only on the real part $\operatorname{Re}(vv^\dagger)$ of each centered complex character vector $v$, each drawn character acts roughly like two real features, halving the complex sampling rank ($\approx 3104$) to a real-part rank of $C_{\mathrm{re}}\approx 1561$. The guideline therefore sets $S=N=10^4$ and $R=1562$, compared with the published counts $S=R=1000$ (Table~\ref{tab:additional}).

Across gate degrees $1$ to $3$, two main results emerge. First, larger sample counts enable training for higher-degree circuits: the published counts converge at degrees $1$ and $2$ but stall near the uniform baseline at degree $3$ (even with cosine decay), whereas the data-driven guideline trains successfully across all three degrees, cutting degree-$3$ test MMD$^2$ by $62.7\%$ (Table~\ref{tab:additional}). An equal split of the same budget matches within $0.14\%$ (Appendix~\ref{app:methods}), so both allocations benefit from the larger budget. Second, low-precision arithmetic remains accurate even without exact $\pm 1$ factors: mixed precision changes mean test MMD$^2$ by less than $0.02\%$ relative to \texttt{fp32} at every degree.

\section{Discussion}
\label{sec:discussion}

Our analysis establishes that the statistical precision required for classical MMD training is set by the training data and kernel rather than by the circuit. For a given dataset and kernel, both the reference sample count $S=N$ and the sampling rank $C$ remain fixed regardless of how many qubits or parameters the circuit has. Estimating $C$ uses only the training data and a small pilot draw of observables, so calibrating the training step never touches the exponentially large state space. Scaling to larger circuits raises the cost per sample--observable pair through the generator count $m$, yet demands more draws only when the data span more directions under the kernel.

Resolving the loss in one step, however, is different from fitting a circuit under a fixed compute budget. Setting $S=N$ matches the worst-case error of the targets, and setting $R=\lceil C\rceil$ resolves the centered Gram matrix. Beyond those scales, extra draws give diminishing returns. Neither count tells us how many updates the optimizer needs. Because step-size decay suppresses sampling noise as the model converges, $(N,\lceil C\rceil)$ gives a reliable starting point without inflating counts late in training, while smaller counts can free budget for more updates when total compute is tight or $N$ is very large.

Numerical precision, by contrast, depends on how closely the circuit fits the data. The local perturbation analysis in Sec.~\ref{sec:bits} indicates why forward rounding creates a fixed error floor that extra draws cannot average out, tightening as larger datasets lower the attainable loss unless limited circuit expressivity or optimization already caps the fit. The concrete format recipe is then established empirically across our benchmarks: \texttt{fp16} forward inputs retain full-precision accuracy up to $N=10^6$, block-scaled \texttt{NVFP4} backward inputs shrink rounding errors alongside the misfits without introducing measurable bias, and \texttt{fp64} stored parameters keep small updates from stalling. Occasional \texttt{fp16} deviations from \texttt{fp32} trace back to individual runs landing in different local minima rather than systematic rounding error.

Beyond qubit IQP circuits, the sampling rank $C$ sets how many features to draw in any random-feature MMD loss. We validate this rule directly on isotropic and structured Pauli-$Z$ kernels and extend it to complex characters in $36$-qudit spectral Born machines~\cite{huang2026}, which are closely related to qudit IQP circuits~\cite{banks2026}. In that qudit benchmark, an equal split of the same pair budget matches within $0.14\%$, leaving open how sensitive the final fit is to the exact $S/R$ ratio at a fixed total budget. More broadly, because Eq.~\eqref{eq:gram-error} needs only independent draws whose outer products average to the centered Gram matrix, we expect $R=\lceil C\rceil$ to carry over to general random-feature kernels~\cite{choi2024} as well as fermionic~\cite{bako2025fermionic}, photonic~\cite{gottlieb2026}, and bosonic~\cite{rubioperez2026} Born machines whenever their MMD loss is estimated by sampling observables.

The reference sample count $S=N$ (or $S=B$ for minibatches) applies whenever each single-sample observable estimate has second moment at most one. That bound caps estimator error at the worst-case target uncertainty. We verify this rule across uniform, spin-symmetric, conditional amplitude-ratio, and qudit character estimators. In fractional IQP circuits~\cite{bako2026}, Fourier estimators whose single-sample estimates remain bounded by one (such as the all-shifts sum at low observable weight) satisfy the same condition, whereas single-shift estimators whose variance grows with observable weight and marginal-subset estimators targeting small probabilities require a separate variance analysis.

Mixed-precision training likewise reaches beyond binary parity circuits. Although qubit IQP steps multiply by exact $\pm 1$ signs, the precision asymmetry comes from the MMD objective. Forward rounding shifts the evaluated parameters persistently, whereas backward rounding scales down with the shrinking misfits. Mixed precision holds across our IQP benchmarks up to $2048$ qubits and on $36$-qudit spectral Born machines, where complex characters replace exact $\pm 1$ parities~\cite{huang2026}. We therefore expect it to carry over to most classically trainable generative models.

\section{Conclusions}
\label{sec:conclusions}

Classical MMD training of IQP circuits needs no more statistical or numerical precision than the training data and kernel support. Setting reference samples to the dataset or minibatch size and observables to the sampling rank calibrates each step from the data and kernel alone, while cosine step-size decay suppresses residual sampling noise during convergence without inflating counts late in training. Combining \texttt{fp16} forward arithmetic and block-scaled \texttt{NVFP4} (or \texttt{fp8}) backward inputs preserves full-precision accuracy while speeding up training by leveraging modern GPU tensor cores.

Three directions follow. First, because observable counts matter most early in training while fixed budgets favor more updates, adaptive schedules could vary $S$ and $R$ alongside the step size without pushing estimator noise below statistical resolution. Second, custom GPU kernels that fuse parity construction, trigonometry, reductions, and quantization around the tensor-core products can remove the remaining runtime overhead, while testing stochastic rounding~\cite{croci2022} could show whether unbiased $4$-bit gradients improve stability further. Third, because matching a fixed kernel's moments does not by itself guarantee sample quality or generalization~\cite{raj2026}, the sampling rank $C$ can guide MMD kernel design by constructing data-driven kernels $P(a)$ beyond isotropic and random families, better aligning the loss with the informative correlations of the data.

\section*{Acknowledgements}

O.B.\ is a fellow of Eurecat's ``Vicente L\'opez'' PhD grant program. This work was partially supported by grants PID2024-157778OB-I00 and AIA2025-163435-C43 from the Spanish Ministry of Science and Innovation, the European Union, and the Agencia Estatal de Investigaci\'on, and grant No.~TSI-100929-2023-2, C\'atedra ENIA UAB-Cru\"{\i}lla, from the Spanish Ministry of Economic Affairs and Digital Transformation and the European Union NextGenerationEU.

Large language models were used to assist with implementing the experiments, improving the GPU performance of the library and checking the grammar of the manuscript. All scientific content was conceived, verified, and approved by the authors, who take full responsibility for it.

\section*{Code and data availability}

We implement the training step and number formats with \texttt{iqp-cond}~\cite{iqpcond}. The experiment code, run configurations and data underlying the figures and tables are available in Ref.~\cite{iqpprecision}.

\bibliographystyle{apsrev4-2}
\bibliography{refs}

\onecolumngrid
\appendix
\renewcommand{\topfraction}{.95}\renewcommand{\bottomfraction}{.95}\renewcommand{\textfraction}{.05}
\renewcommand{\floatpagefraction}{.85}\setcounter{topnumber}{4}\setcounter{bottomnumber}{4}\setcounter{totalnumber}{8}
\setlength{\intextsep}{5pt plus 1pt minus 1pt}
\setlength{\textfloatsep}{6pt plus 1pt minus 1pt}
\setlength{\floatsep}{6pt plus 1pt minus 1pt}
\setlength{\abovecaptionskip}{2pt}
\renewcommand{\arraystretch}{0.98}
\raggedbottom

\section{Experiment details}
\label{app:methods}

\subsection{Common settings}

Format tests compare each run with an \texttt{fp32} run that shares its initialization, samples and observables. By default we initialize parameters from $\mathcal{N}(0,1/m)$, store them in \texttt{fp64} and use \texttt{fp32} reference steps. The reference-sample sweep in Fig.~\ref{fig:counts}a also stores parameters in \texttt{fp32}. Figure~\ref{fig:counts} averages each readout with the two before it before computing gaps, with readouts every $500$ steps in Fig.~\ref{fig:counts}a and every $1000$ steps after the first $1000$ in Fig.~\ref{fig:counts}b, while budget and format tests use the final readout. At $16$ qubits we test complete $2$-local, square-grid and heavy-hex circuits on Ising and teacher data, whereas larger teachers combine $16$-qubit blocks and the $N$-scaling teacher runs use the teacher's own generators. 

\begin{itemize}\setlength{\itemsep}{0pt}\setlength{\topsep}{3pt}\setlength{\parsep}{0pt}
  \item IQP teachers have all single-qubit generators plus random pairs at edge probability $2.5\ln n/n$, the sparse regime of Ref.~\cite{shen2026}, with angles in $[-\pi/8, \pi/8]$.
  \item On the $16$-qubit periodic Ising lattice ($\beta=1/3$) we average two independent uniform draws from $[0,2)$ per undirected edge following Ref.~\cite{recioarmengol2026} and sample the Boltzmann distribution exactly. Larger lattices use independent Metropolis chains and a common coupling scale calibrated to the $16$-qubit nearest-neighbor correlation.
  \item The random-bond Ising chain is an open chain $p(s) \propto \exp(\beta\sum_i J_i s_i s_{i+1})$ with random-sign $J_i$ of magnitude in $[0.5, 1.5]$ and $\beta$ setting the correlation length to $n/4$. Independent bonds give exact samples and closed-form expectation values. Runs use complete $2$-local circuits up to $256$ qubits (and $16$-neighbor banded $2$-local circuits at $512$ and $1024$ qubits) with the covariance initialization of Refs.~\cite{recioarmengol2026,iqpopt2025}, because random starts stall near the uniform law~\cite{lerch2026}.
  \item Unconditional Curie--Weiss runs use $\beta=1.3$.
  \item For cropped MNIST, the true distribution is the empirical distribution of all $50\,000$ training crops.
\end{itemize}

For a Gaussian kernel of bandwidth $\sigma$, each qubit enters independently with probability $p_\sigma=(1-e^{-1/(2\sigma^2)})/2$. We label the kernel by its mean weight $np_\sigma$. The mixture gives equal weight to Gaussian kernels of mean weights $2$ and $8$. Released models retain their published mixtures.

For conditional Curie--Weiss, we use an open rectangular lattice and a parity encoder. We draw a minibatch with replacement from a pool of $10\,000$ examples per training temperature. Each step samples one bandwidth uniformly from Gaussian kernels of mean weights $2$ and $4$, each conditioned separately on nonidentity observables. We compute the minibatch sampling rank $C_B$ once on the first $450$ examples per temperature and bandwidth. The cosine schedule decays from $0.0409$ to $8.8\%$ of that value. We evaluate MMD$^2$ against exact target moments using $4096$ reference samples and $4096$ observables per bandwidth, averaging the two bandwidth scores equally.

For the anisotropic kernel, we draw independent $u_i\sim U[-1/2,1/2]$ once and scale $4^{u_i}$ to give inclusion probabilities summing to $4$. The random kernel mixes four such product laws equally, each with independent draws and probabilities proportional to $8^{u_i}$ summing to $3$. The convolutional kernel chooses a center pixel uniformly and includes each pixel within distance $d\leq1.5$ independently with probability $e^{-d^2/2}$.

\subsection{Observable counts and the step size}
\label{app:step-results}

For Fig.~\ref{fig:counts}b we compute $C$ exactly with a Walsh--Hadamard transform; for the $N$-scaling teacher runs and larger systems we estimate the numerator of Eq.~\eqref{eq:c} by sampling observables (matching counts within each pair) until the relative standard error falls below $1\%$. For the $N$-scaling teacher runs, we warm-start near the teacher angles (perturbed independently by $\mathcal N(0,0.005^2)$), use nested samples from one draw, and refine the mean of the \texttt{fp32} endpoints with eight Newton steps on the exact training objective to compute $F_N$. In the six- and seven-bit precision sweep (at eight exponent bits), increasing forward precision from six to seven bits reduces the mean excess from $0.44\%$ to $0.05\%$ of $F_N$ at $N=5000$ and from $86.1\%$ to $35.1\%$ at $N=10^6$.

Across the individual seeds behind Fig.~\ref{fig:counts}, at $R=C$, eight gaps exceed $+5\%$ and eight fall below $-5\%$. On $16$-qubit $2$-local Ising and teacher data with Gaussian (mean weight $4$), a constant step of $10^{-2}$ raises final MMD$^2$ over cosine decay by $19\%$, $45\%$ and $64\%$ on Ising and $25\%$, $53\%$ and $80\%$ on the teacher at $R=C$, $C/4$ and $C/8$, respectively. At $R=C/4$ with cosine decay, holding one fixed observable set throughout training gives median paired ratios of population MMD$^2$ of $73$ on Ising and $24$ on the teacher relative to redrawing every step.

\begin{figure}[!ht]
\centering
\includegraphics[width=\textwidth]{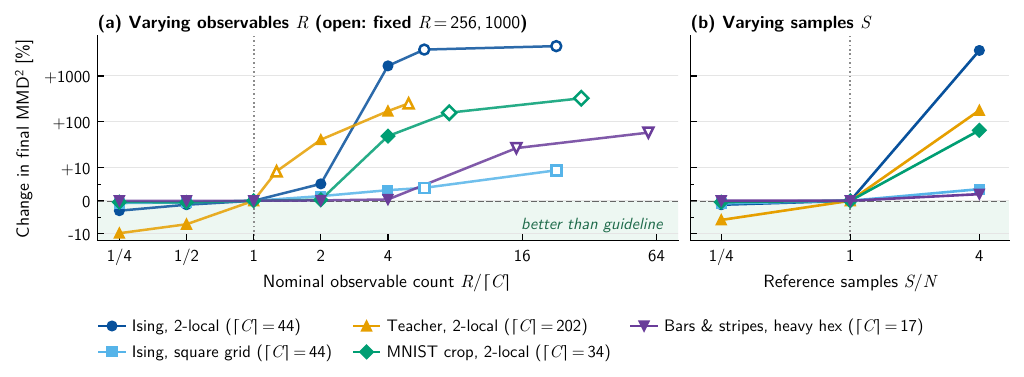}
\caption{Final population MMD$^2$ at a fixed total budget of sample--observable pairs (median percentage change relative to the guideline across five seeds in five $16$-qubit settings; Gaussian kernel of mean weight $4$, except convolutional for bars and stripes). The guideline runs $16\,000$ steps at $S=N=5000$ and $R=\lceil C\rceil$; other runs adjust step counts to match total pairs within $0.05\%$ (cosine decay from $10^{-3}$ to zero). (a) Varying $R$ at $S=N$ (filled: nominal multiples of $C$; open: fixed $R=256, 1000$ plotted at $R/\lceil C\rceil$). (b) Varying $S$ at $R=\lceil C\rceil$. Axes are logarithmic horizontally and symlog vertically (linear within $\pm 10\%$).}
\label{fig:equal-compute}
\end{figure}

\subsection{Number formats}
\label{app:format-tests}

We use $95\%$ Student's $t$ upper and lower bounds (each at $\alpha=0.05$) on the mean log ratio to the matching \texttt{fp32} run. A setting passes if the upper bound is below $\log 1.05$ and fails if the lower bound is above it. Otherwise it remains unresolved. Coverage assumes approximately normal log ratios conditional on the data and evaluation draws.

We emulate rounding with \texttt{fp32} products, rounding to nearest with ties to even. The \texttt{fp8}, \texttt{fp6} and \texttt{fp4} formats use \texttt{E4M3}, \texttt{E2M3} and \texttt{E2M1}, respectively, with one scale per tensor. We also test \texttt{E5M2} for the backward input. \texttt{NVFP4} uses an \texttt{E4M3} scale per block of $16$ along the reduction axis, which for the backward input runs over reference samples. In the joint \texttt{fp16} tests of Fig.~\ref{fig:formats}, we compute sines in \texttt{fp32}, scale the phase gradient by a power of two before casting and undo the scaling after the product.

Each test in Fig.~\ref{fig:formats} uses five seeds per dataset, except the joint $16$-bit tests in (a) at $N=5000$ (ten seeds). Our large-scale validation from $16$ to $1024$ qubits typically uses five or ten matched initializations per setting. With \texttt{bf16} forward and \texttt{NVFP4} backward inputs, $15$ of $395$ seeds exceed $+5\%$ and $9$ fall below $-5\%$, compared with $138$ and $14$ of $325$ for \texttt{fp8}. The \texttt{bf16} recipe passes $43$ of $49$ tests (including all $12$ where \texttt{fp8} fails) and fails none; the six unresolved settings have geometric mean increases of $1.8\%$ to $3.3\%$, except the $64$-qubit Ising lattice under the mixture kernel ($12.0\%$, upper bound $28.7\%$), where the median change is $+0.02\%$ but two of ten runs worsen by $65.8\%$ and $86.8\%$. Through $64$ qubits, replacing \texttt{fp32} with \texttt{fp64} changed final MMD$^2$ by less than $0.0023\%$ across all $35$ seeds.

The \texttt{fp16} recipe passes $33$ of $37$ tested settings ($235$ seeds across all five dataset families, including all $11$ anisotropic, random-mixture and convolutional settings on Ising, teacher and chain benchmarks from $16$ to $1024$ qubits at $N=5000$) and fails none. Every unresolved setting has a median within $0.05\%$ of \texttt{fp32}. Each includes one or two large deviations ($-98.8\%$ and $+93.1\%$ among $30$ Ising seeds at $N=50\,000$, $+24\%$ among ten anisotropic teacher seeds at $N=50\,000$, $+32.1\%$ among five $64$-qubit mixture-kernel Ising seeds, and $+38.4\%$ among ten convolutional MNIST seeds).

\subsection{Released models}

We average test MMD$^2$ and statistical resolution across ten Gaussian bandwidths. We score $2$D Ising exactly and larger models on the full test set with $20$ shared batches of $3000$ observables and $3000$ reference samples per bandwidth. We omit diagonal pairs when estimating squared target means. Standard errors condition on these draws. On MNIST, the two-sample U-statistic estimates a discrepancy of $10.1$ units of statistical resolution between the training and test source distributions, while the squared MMD between the empirical distributions is $16.1$ units. Both retraining and guideline runs use a \texttt{bf16} forward pass, \texttt{NVFP4} phase gradients and Adam with cosine decay from $10^{-3}$ to zero. Per-bandwidth observable allocations are $(20,18)$ for Ising, $(32,35,37)$ for D-Wave, $(242,270,280)$ for genomic data, $(102,115,118)$ for MNIST and $(40,45,46)$ for the scale-free network.

\begin{table}[!ht]
\centering
\caption{Test MMD$^2$ for released IQP models~\cite{recioarmengol2026} and guideline runs. Released gives published scores in units of statistical resolution; Retrained $\Delta$ is the percentage change after retraining at published counts ($S=1000$, $1000$ observables/bandwidth). The last two columns compare the guideline against retraining at equal steps and equal total $SR$-pairs (mean $\pm$ SD over four paired runs; negative means lower test MMD$^2$). Pairs/step is the guideline-to-published $SR$ ratio.}
\label{tab:released}
\small\setlength{\tabcolsep}{5pt}
\begin{tabular*}{\linewidth}{@{\extracolsep{\fill}}lrrrrrr@{}}
\toprule
 & & & & & \multicolumn{2}{c}{Guideline vs.\ retrained [\%]} \\
\cmidrule(lr){6-7}
Model & Qubits & Pairs/step & Released [res.] & Retrained $\Delta$ [\%] & Equal steps & Equal total pairs \\
\midrule
$2$D Ising & $16$ & $0.095\times$ & $0.88$ & $-51$ & $-0.2 \pm 3.2$ & $-3.7 \pm 3.2$ \\
D-Wave & $484$ & $0.347\times$ & $78$ & $-6$ & $+3.09 \pm 0.24$ & $+0.21 \pm 0.07$ \\
MNIST & $784$ & $5.58\times$ & $113$ & $-27$ & $-5.17 \pm 0.43$ & $+38.8 \pm 0.8$ \\
Genomic & $805$ & $0.881\times$ & $2.8$ & $-22$ & $+0.79 \pm 0.36$ & $-0.82 \pm 0.25$ \\
Scale-free network & $1000$ & $0.873\times$ & $160$ & $-10$ & $+11.44 \pm 0.09$ & $+8.92 \pm 0.07$ \\
\bottomrule
\end{tabular*}
\end{table}

\subsection{Spectral Born machines, parity-check datasets and $20$-qubit models}
\label{app:additional}

For the $16$-state clock model~\cite{huang2026} ($6\times 6$ periodic lattice, $T=0.7$, $10^4$ training and test rows, $10^4$ steps), we use \texttt{bf16} forward rounding, \texttt{fp32} parameters and \texttt{NVFP4} phase gradients (other backward operand in \texttt{fp32}), with fixed phase $\pi\sum_j z_j^2/16$, zero single-qudit starts and pair parameters from $\mathcal N(0,10^{-6})$. We sample the complete-graph heat kernel (mean weight $3$) including the identity; substituting the real-part squared Frobenius norm $(\|v\|^4+|v^\top v|^2)/2$ of a centered complex character vector $v$ into Sec.~\ref{sec:masks} gives $R=1562$. All fits remain far from the clock model's energy, so these results establish only the relative performance of training settings. At the published counts ($S=R=1000$), cosine decay gives test MMD$^2$ values of $5.201 \pm 0.006$, $5.438 \pm 0.007$ and $11.0 \pm 1.0$ in units of $10^{-4}$ at degrees $1$ to $3$, respectively. At the same sample--observable budget as the guideline, an equal split ($S=R=3952$) yields $5.046 \pm 0.005$, $5.051 \pm 0.005$ and $5.062 \pm 0.004$ in the same units, within $0.14\%$ of both the \texttt{fp32} and mixed-precision guideline results (Table~\ref{tab:additional}).

For the parity-check datasets of Kurkin \textit{et al.}~\cite{kurkin2025} ($N=2000$, uniform observable weights, generators up to weight six), we compare mixed precision at guideline counts against \texttt{fp32} at $S=R=1000$ over $10\,000$ Adam steps with cosine decay from $10^{-3}$ to zero. At $12$, $14$ and $16$ qubits, the baseline mean total variation distance reaches its minimum at steps $9700$, $9900$ and $7200$, whereas the guideline first matches or improves on these minima at steps $6900$, $5200$ and $700$ (measured every $100$ steps). At $16$ qubits ($C\approx0.89N$), the guideline mean distance reaches $0.726$ at step $3600$ before rising to $0.739$.

For the $20$-qubit Hopfield Boltzmann and Bernoulli mixture datasets of Tolotti \textit{et al.}~\cite{tolotti2026}, we use a complete $2$-local circuit with $S=N=1000$, allocate $(14,16,16)$ and $(15,15,15)$ observables across the three Gaussian bandwidths, and decay the step size over the last quarter; the comparison uses a constant step size, $S=400$ and $3072$ mixture observables (both run $5120$ \texttt{fp32} steps; Table~\ref{tab:additional}).

\begin{table}[!htb]
\centering
\caption{Guideline results for the $36$-qudit clock model, parity-check datasets, and $20$-qubit Hopfield Boltzmann and Bernoulli mixture models (mean $\pm$ SD over five runs; negative $\Delta$ indicates improvement; Pairs/step is the guideline-to-baseline $SR$ ratio). The clock-model baseline uses published constant-step counts ($S=R=1000$) versus the guideline ($S=10^4$, $R=1562$).}
\label{tab:additional}
\small\setlength{\tabcolsep}{5pt}
\begin{tabular*}{\linewidth}{@{\extracolsep{\fill}}llrrrr@{}}
\toprule
Benchmark & Size & Pairs/step & Baseline & Guideline & $\Delta$ [\%] \\
\midrule
\multicolumn{6}{@{}l}{\textit{Clock model~\cite{huang2026}, test MMD$^2$ [$10^{-4}$] (uniform baseline $13.7$)}} \\
\addlinespace[2pt]
\hspace{0.8em}Degree $1$ & $36$ qudits & $15.6\times$ & $5.124 \pm 0.013$ & $5.051 \pm 0.004$ & $-1.4$ \\
\hspace{0.8em}Degree $2$ & $36$ qudits & $15.6\times$ & $5.565 \pm 0.018$ & $5.058 \pm 0.002$ & $-9.1$ \\
\hspace{0.8em}Degree $3$ & $36$ qudits & $15.6\times$ & $13.59 \pm 0.26$ & $5.067 \pm 0.002$ & $-62.7$ \\
\midrule
\multicolumn{6}{@{}l}{\textit{Parity checks~\cite{kurkin2025}, total variation distance}} \\
\addlinespace[2pt]
\hspace{0.8em}Parity ($R=699$) & $12$ qubits & $1.40\times$ & $0.3590 \pm 0.0013$ & $0.3560 \pm 0.0012$ & $-0.9$ \\
\hspace{0.8em}Parity ($R=1332$) & $14$ qubits & $2.66\times$ & $0.583 \pm 0.002$ & $0.572 \pm 0.003$ & $-2.0$ \\
\hspace{0.8em}Parity ($R=1784$) & $16$ qubits & $3.57\times$ & $0.7310 \pm 0.0014$ & $0.7388 \pm 0.0006$ & $+1.1$ \\
\midrule
\multicolumn{6}{@{}l}{\textit{$20$-qubit models~\cite{tolotti2026}, test MMD$^2$ [$10^{-4}$]}} \\
\addlinespace[2pt]
\hspace{0.8em}Hopfield Boltzmann ($R=46$) & $20$ qubits & $0.037\times$ & $3.3 \pm 0.4$ & $3.2 \pm 0.2$ & $-2.6$ \\
\hspace{0.8em}Bernoulli mixture ($R=45$) & $20$ qubits & $0.037\times$ & $181.2 \pm 0.3$ & $180.7 \pm 0.2$ & $-0.3$ \\
\bottomrule
\end{tabular*}
\end{table}

\end{document}